\documentclass[
reprint,
superscriptaddress,
 amsmath,amssymb,
 aps,
]{revtex4-2}

\usepackage[caption=false]{subfig} 
\usepackage{graphicx}
\usepackage{dcolumn}
\usepackage{bm}
\usepackage{mathtools} 
\usepackage{hyperref}
\usepackage{braket} 
\usepackage{graphicx,color,hyperref,xcolor}
\usepackage{soul}

\definecolor{mygreen}{rgb}{0.25,0.5,0.25}

\begin{document}

\title{Cavity-mediated nonlocality collapses Dirac cones without symmetry breaking}
\author{Jie-Cheng Feng}
\affiliation{Max Planck Institute for the Structure and Dynamics of Matter and Center for Free-Electron Laser Science, Luruper Chaussee 149, Hamburg 22761, Germany}
\affiliation{Institut für Theorie der Statistischen Physik, RWTH Aachen University, 52056 Aachen, Germany}
\affiliation{The Hamburg Center for Ultrafast Imaging, Hamburg 22761, Germany}

\author{Ceren B. Dağ}
\affiliation{Department of Physics, Indiana University, Bloomington, Indiana 47405, USA}
\affiliation{Department of Physics, Harvard University, 17 Oxford Street Cambridge, MA 02138, USA}

\author{Vasil Rokaj}
\affiliation{Department of Physics, Villanova University, Villanova, Pennsylvania 19085, USA}

\author{Hang Liu}
\affiliation{Max Planck Institute for the Structure and Dynamics of Matter and Center for Free-Electron Laser Science, Luruper Chaussee 149, Hamburg 22761, Germany}

\author{Dante M. Kennes}
\affiliation{Max Planck Institute for the Structure and Dynamics of Matter and Center for Free-Electron Laser Science, Luruper Chaussee 149, Hamburg 22761, Germany}
\affiliation{Institut für Theorie der Statistischen Physik, RWTH Aachen University, 52056 Aachen, Germany}

\author{Angel Rubio}
\affiliation{Max Planck Institute for the Structure and Dynamics of Matter and Center for Free-Electron Laser Science, Luruper Chaussee 149, Hamburg 22761, Germany}
\affiliation{The Hamburg Center for Ultrafast Imaging, Hamburg 22761, Germany}
\affiliation{Nano-Bio Spectroscopy Group, Departamento de Física de Materiales, Universidad del País Vasco, 20018 San Sebastian, Spain}
\affiliation{Initiative for Computational Catalysis (ICC), Flatiron Institute, 162 Fifth Avenue, New York, New York 10010, USA}

\date{\today}

\begin{abstract}

Photons can mediate interactions across atomic, molecular, and solid-state platforms, providing a general route to controlling quantum many-body systems.
Inside cavities, photon fields are commonly approximated as uniform, yielding infinite-range interactions.
However, we show here that finite interaction range can be an independent control parameter that qualitatively alters material properties even at fixed light-matter coupling strength.
In graphene coupled to a linearly polarized cavity, nonlocal interactions drive a collapse of the Dirac cone, displacing the surrounding low-energy states to finite energies while preserving the symmetry-protected crossing.
For sufficiently long-range interactions, this leads to a quasi-gap, depleting the density of states in the vicinity of the zero-measure node, and producing an optical absorption threshold.
In realistic cavities, the momentum extent of the collapse depends on the cavity and sample sizes.
Together, these findings underscore the importance of spatial nonlocality in understanding light–matter interactions and their effects on material properties.

\end{abstract}

\maketitle

Cavity quantum electrodynamics (cavity QED) provides a powerful framework for controlling quantum systems through coupling to confined electromagnetic modes \cite{raimondManipulatingQuantumEntanglement2001,ritschColdAtomsCavitygenerated2013,garcia-vidalManipulatingMatterStrong2021c,mivehvarCavityQEDQuantum2021}.
Cavity photons can mediate effective interactions that generate collective ordering and dynamics in atomic ensembles \cite{baumannDickeQuantumPhase2010,mottlRotonTypeModeSoftening2012,landigQuantumPhasesCompeting2016,vaidyaTunableRangePhotonMediatedAtomic2018,norciaCavitymediatedCollectiveSpinexchange2018},
reshape chemical reactivity, transport, and energy transfer in molecular systems \cite{hutchisonModifyingChemicalLandscapes2012,orgiuConductivityOrganicSemiconductors2015,thomasGroundStateChemicalReactivity2016a,xiangIntermolecularVibrationalEnergy2020,ahnModificationGroundstateChemical2023a},
modify electronic, magnetic, and superconducting properties in solids \cite{appuglieseBreakdownTopologicalProtection2022a,jarcCavitymediatedThermalControl2023a,kerenCavityalteredSuperconductivity2026c,zhangCavityEnhancedSuperconductivity2026,wangEvidenceVacuumenhancedSuperconductivity2026,mehioCavityengineeredFerroelectricitySrTiO$_3$2026}.
Despite this breadth, cavity-induced effects are generally characterized by the light--matter coupling strength $g$, with the cavity frequency and polarization serving as additional control parameters \cite{sentefCavityQuantumelectrodynamicalPolaritonically2018g,schlawinCavityMediatedElectronPhotonSuperconductivity2019,wangCavityQuantumElectrodynamical2019a,forn-diazUltrastrongCouplingRegimes2019,friskkockumUltrastrongCouplingLight2019,hubenerEngineeringQuantumMaterials2021c,schlawinCavityQuantumMaterials2022b}.
A common theoretical simplification is the long-wavelength approximation, in which the cavity field is treated as spatially uniform over the matter system and the resulting photon-mediated interaction is therefore effectively infinite-ranged \cite{dickeCoherenceSpontaneousRadiation1954,tavisExactSolutionMoleculeRadiationField1968,mottlRotonTypeModeSoftening2012,landigQuantumPhasesCompeting2016,vaidyaTunableRangePhotonMediatedAtomic2018,defenuLongrangeInteractingQuantum2023,kiffnerManipulatingQuantumMaterials2019a,mazzaSuperradiantQuantumMaterials2019,liManipulatingIntertwinedOrders2020,ashidaCavityQuantumElectrodynamics2021,rokajFreeElectronGas2022,
luCavityenhancedSuperconductivityMgB22024,dagEngineeringTopologyGraphene2024,liuCavitymediatedElectronelectronInteractions2025,yangQuantumHallEffect2026,huangUniversalPhaseTransitions2026,quanSymmetryRulesCavity2026}
.

In a realistic cavity, however, the field has a finite spatial extent $L_c$, corresponding to a characteristic momentum width $q_c\sim L_c^{-1}$ and hence a finite range of the photon-mediated interaction.
At fixed total interaction strength, varying $L_c$ changes the momentum dependence of the interaction and can significantly reconstruct the electronic structure.
Although spatially structured fields and finite-range photon-mediated interactions have been considered in several settings \cite{vaidyaTunableRangePhotonMediatedAtomic2018,guoSignChangingPhotonMediatedAtom2019,andolinaTheoryPhotonCondensation2020,ciutiCavitymediatedElectronHopping2021,masalaevaTuningPhotonMediatedInteractions2023,bonifacioLaserPaintedCavityMediatedInteractions2024,svendsenEffectiveEquilibriumTheory2025a,frankFateFermiSurface2026}, their spatial range has not been systematically treated as an independent control parameter for the electronic properties of quantum materials.
For a finite material, its consequences further depend on the ratio between $L_c$ and the sample size $L_s$, making cavity and sample geometry an intrinsic part of the many-body problem.

\begin{figure}[t]
  \centering
  \subfloat[\label{fig:local}]{%
    \includegraphics[width=0.99\linewidth]{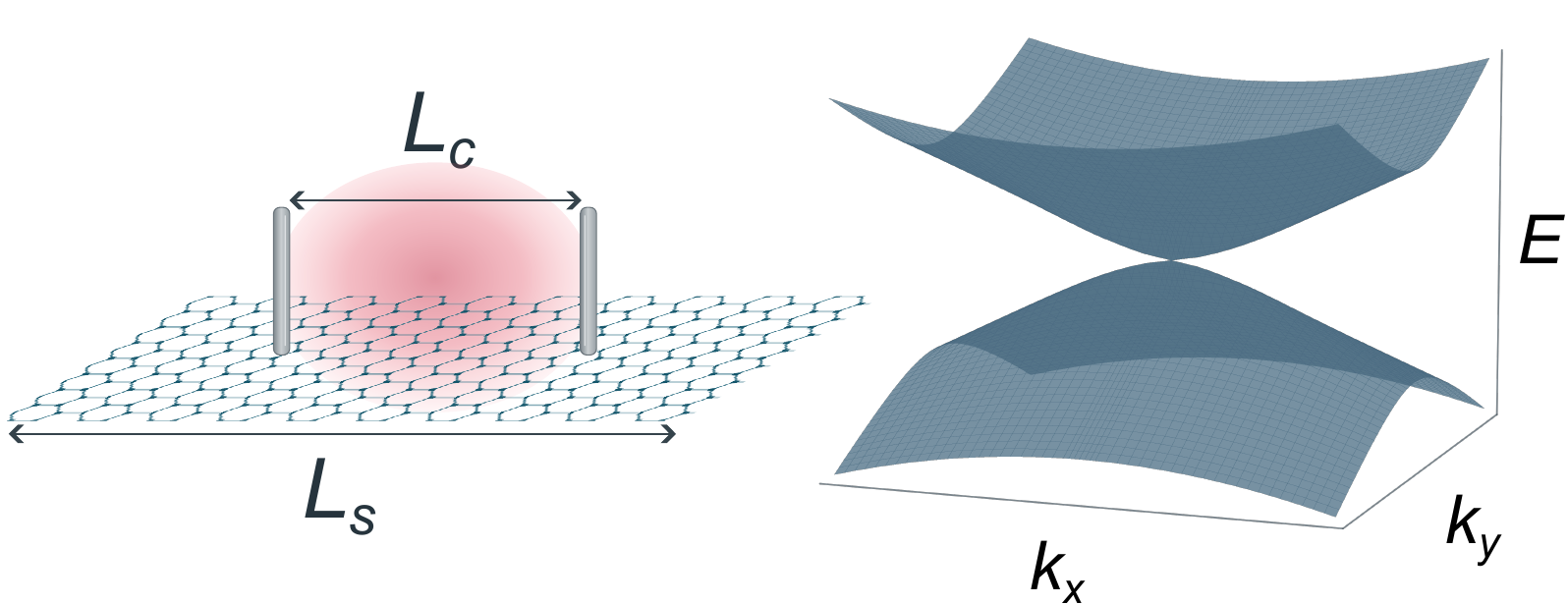}%
  }
  \vspace{-0.5cm}
  \subfloat[\label{fig:illus_nonlocal}]{%
    \includegraphics[width=0.99\linewidth]{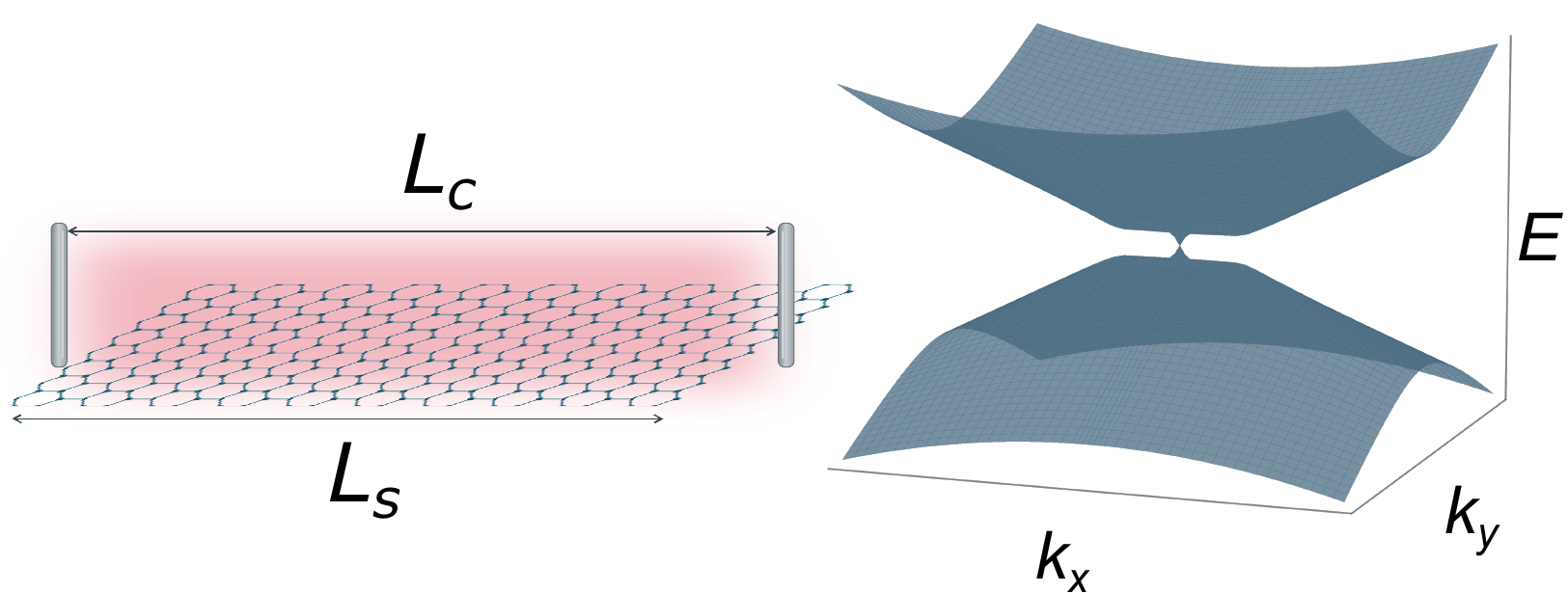}%
  }
  \caption{\label{fig:illustration_combined}
    Schematic illustration of graphene coupled to a linearly polarized cavity and the corresponding Dirac dispersions for (a) relatively local ($L_c<L_s$) and (b) strongly nonlocal ($L_c\gtrsim L_s$) cavity-mediated interactions. 
    The red shading represents the cavity field, with lateral extent $L_c$, while $L_s$ denotes the sample size. 
    In the nonlocal regime, the low-energy continuum is displaced to finite energies while the symmetry-protected Dirac point remains intact.} 
\end{figure}

In this work, we demonstrate this principle using graphene coupled to a linearly polarized cavity.
Unlike a chiral cavity, which can break time-reversal symmetry and generate a Dirac mass, a linearly polarized cavity preserves both time-reversal and inversion symmetries and therefore cannot open a conventional mass gap \cite{wangCavityQuantumElectrodynamical2019a,dagEngineeringTopologyGraphene2024,okaFloquetEngineeringQuantum2019,tayTerahertzChiralPhotoniccrystal2025,m.kulkarniRealizationChiralPhotoniccrystal2026}.
Nevertheless, as the interaction range increases at fixed coupling strength, we find surprisingly that the low-energy continuum surrounding the symmetry-protected crossing is shifted to finite energies, while the crossing itself remains intact, as illustrated in Fig.~\ref{fig:illustration_combined}.
We refer to this nonlocality-driven phenomenon as Dirac-cone collapse.
In the spatially uniform, infinite-range limit, the collapse becomes singular: the Dirac cone reduces to a single state, hence occupying a zero-measure in the thermodynamic limit. 
For sufficiently long-range interactions, the depletion of low-energy states gives rise to a quasi-gapped density of states and an anisotropic optical absorption threshold, while the Hall conductivity remains zero.
Accessing this regime requires not only strong coupling but also a cavity field that is sufficiently uniform across the sample.
Our results establish the spatial range of cavity photons as an independent control parameter in cavity quantum materials and show that finite cavity and sample sizes can be crucial for the resulting many-body physics.

\textit{Cavity-mediated nonlocal interactions and Dirac cone collapse.---} 
We consider charge-neutral graphene coupled to a linearly polarized cavity field. 
Since the photon momentum is much smaller than the separation between the two valleys, intervalley scattering can be neglected, and the spin and valley indices are suppressed below.
For a cavity field polarized along the \(x\) direction, the microscopic Hamiltonian is
\begin{align}
H={}& H_{\rm e} 
+
\sum_{\mathbf q}
\hbar\omega_{\mathbf q}
a_{\mathbf q}^{\dagger}a_{\mathbf q}
+
\sum_{\mathbf k,\mathbf q}
g_{\mathbf q}\,
\Psi_{\mathbf{k}+\mathbf q}^{\dagger}
\sigma_x
\Psi_{\mathbf k}
\left(
a_{\mathbf q}+a_{-\mathbf q}^{\dagger}
\right),
\nonumber\\
H_{\rm e}&=
\sum_{\mathbf k}
\Psi_{\mathbf k}^{\dagger}
\hbar v_F
\left(k_x\sigma_x+k_y\sigma_y\right)
\Psi_{\mathbf k},
\label{eq:main_microscopic_H}
\end{align}
where $\sigma_i$ for $i=x,y,z$ are the Pauli matrices, \(\hbar\) is the reduced Planck constant, \(v_F\simeq10^6~\mathrm{m\,s^{-1}}\) is the Fermi velocity of graphene, and \(\Psi_{\mathbf k}=(c_{A,\mathbf k},c_{B,\mathbf k})^{T}\).
Here \(c_{A/B,\mathbf k}\) annihilates an electron on the \(A/B\) sublattice with momentum $\mathbf{k}$, \(a_{\mathbf q}\) annihilates a cavity photon with momentum $\mathbf{q}$, and the light--matter coupling strength is assumed to be real and defined by $ g_{\mathbf q}=e v_F A_{\mathbf q},$ where \(e>0\) is the elementary charge and \(A_{\mathbf q}\) is the amplitude of the vacuum vector potential.
Since the low-energy Dirac continuum Hamiltonian is linear in momentum, it does not contain an explicit \(A^2\) term. 
However in a more complete lattice description, there is a diamagnetic contribution, which can renormalize both the cavity frequency and the vacuum-field amplitude \cite{hagenmullerCavityQEDGraphene2012,macdonaldDrudeWeightCyclotron2012,dagEngineeringTopologyGraphene2024,liuCavitymediatedElectronelectronInteractions2025}. 
We therefore should interpret \(g_{\mathbf q}\) and \(\omega_{\mathbf q}\), including the values quoted below, as the corresponding renormalized parameters.


When the cavity frequency is larger than the relevant electronic energy scales and the light--matter coupling, the photons can be perturbatively eliminated using a Schrieffer--Wolff transformation~\cite{luttingerMotionElectronsHoles1955,schriefferRelationAndersonKondo1966}.
After projection onto the photon vacuum, the effective interaction can be written as

\begin{align}
H_{\mathrm{eff}}
={}&
H_{\mathrm e}
-
\sum_{\mathbf k,\mathbf k',\mathbf q}
\Gamma_{q_c}(\mathbf q)
\left(
\Psi_{\mathbf{k}+\mathbf q}^{\dagger}
\sigma_x
\Psi_{\mathbf k}
\right)
\left(
\Psi_{\mathbf{k}'-\mathbf q}^{\dagger}
\sigma_x
\Psi_{\mathbf k'}
\right),
\nonumber\\
\Gamma_{q_c}(\mathbf q)
&=
\Gamma_{\mathrm{total}}
\frac{\Theta(q_c-|\mathbf q|)}
{\displaystyle\sum_{\mathbf q'}
\Theta(q_c-|\mathbf q'|)},
\qquad
\Gamma_{\mathrm{total}}
=
\frac{g^2}{\hbar\omega_c}.
\label{eq:main_effective_interaction}
\end{align}
We assume that the cavity frequency is approximately dispersionless, $\omega_{\mathbf q}\simeq\omega_c$ in the momentum window $|\mathbf q|<q_c$.
Within this window, the light--matter coupling is taken to be constant as well, $g_{\boldsymbol{q}} = g$.
The Heaviside function $\Theta(q_c-|\mathbf q|)$ equals unity for $|\mathbf q|\leq q_c$ and zero for $|\mathbf q|>q_c$, thereby defining a sharp momentum-space cutoff.
The normalization fixes the total interaction strength to $\Gamma_{\mathrm{total}}$ for every $q_c$, allowing the range to be varied independently of the coupling strength.
The derivation of the effective interaction is given in Ref.~\cite{SM} .

This step profile provides a minimal description of cavity-mediated nonlocality arising from finite lateral confinement, without specifying the detailed cavity geometry.
In real space, it corresponds to a photon field that is approximately uniform over separations $r\lesssim L_c$, with $L_c\sim q_c^{-1}$.
Increasing $q_c$ therefore makes the cavity-mediated interaction more local, whereas $q_c\rightarrow0$ recovers the spatially uniform, infinite-range limit, $\Gamma_{q_c}(\mathbf q)\rightarrow\Gamma_{\mathrm{total}}\delta_{\mathbf q,0}$.
Fig.~\ref{fig:illustration_combined} schematically contrasts these two regimes.
A relatively local interaction produces only a smooth deformation of the Dirac cone.
By contrast, as we will show, a sufficiently nonlocal interaction can shift the nearby finite-momentum states away from the Dirac node.
Replacing the step profile with a normalized Gaussian of comparable width would yield a similar Dirac-cone reconstruction, confirming that the effect does not depend on the details of the cutoff.

We treat Eq.~\eqref{eq:main_effective_interaction} within the Hartree--Fock approximation and restrict ourselves to a translationally invariant normal state without time-reversal and inversion symmetry breaking. 
The single-particle Hamiltonian and eigenenergies take the form
\begin{align}
&H_{\mathrm{HF}}
=
\sum_{\mathbf k}
\Psi_{\mathbf k}^{\dagger}
\left[
d_x(\mathbf k)\sigma_x+d_y(\mathbf k)\sigma_y
\right]
\Psi_{\mathbf k},
\nonumber\\
&E_{\pm}(\mathbf k)=\pm E(\mathbf k),
\qquad
E(\mathbf k)=
\sqrt{d_x^2(\mathbf k)+d_y^2(\mathbf k)}.
\label{eq:main_HF_Hamiltonian}
\end{align}
At charge neutrality, the two functions \(d_x\) and \(d_y\) obey
\begin{align}
d_x(\mathbf k)
={}&
\hbar v_F k_x
-
\sum_{\mathbf q}
\Gamma_{q_c}(\mathbf q)
\frac{d_x(\mathbf{k}+\mathbf q)}
{E(\mathbf{k}+\mathbf q)}
\tanh\left[
\frac{E(\mathbf{k}+\mathbf q)}
{2k_{\mathrm B}T}
\right],
\nonumber\\
d_y(\mathbf k)
={}&
\hbar v_F k_y
+
\sum_{\mathbf q}
\Gamma_{q_c}(\mathbf q)
\frac{d_y(\mathbf{k}+\mathbf q)}
{E(\mathbf{k}+\mathbf q)}
\tanh\left[
\frac{E(\mathbf{k}+\mathbf q)}
{2k_{\mathrm B}T}
\right].
\label{eq:main_self_consistency}
\end{align}
$k_B$ is the Boltzmann constant, $T$ is the temperature, and details of the Hartree--Fock decoupling are given in Ref.~\cite{SM}. 
The opposite signs of the two self-energy contributions arise from the $\sigma_x$ coupling to the $x$-polarized cavity field and produce an anisotropic energy spectrum.
The self-consistent equations directly show why the Dirac point remains protected.
Because $\Gamma_{q_c}(\mathbf q)=\Gamma_{q_c}(-\mathbf q)$, they preserve the odd parity $d_i(-\mathbf k)=-d_i(\mathbf k)$.
Consequently, $d_x(\mathbf 0)=d_y(\mathbf 0)=0$, and the exact Dirac crossing remains gapless at any interaction strength.
However, this symmetry condition fixes only the crossing at $\mathbf k=0$ and does not prevent a reconstruction of the surrounding states.

\begin{figure}[t]
  \centering
  \subfloat[\label{fig:qc_band}]{%
    \includegraphics[width=0.8\linewidth]{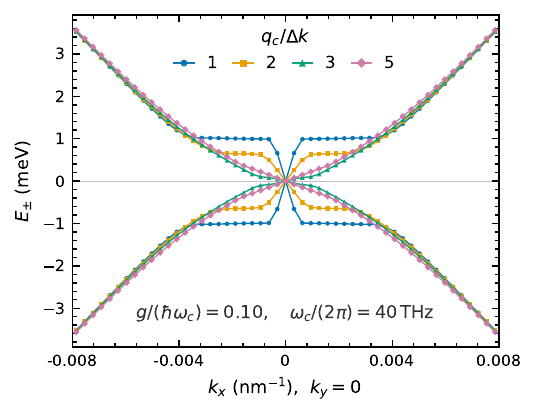}%
  }
  \vspace{-0.5cm}
  \subfloat[\label{fig:g_band}]{%
    \includegraphics[width=0.8\linewidth]{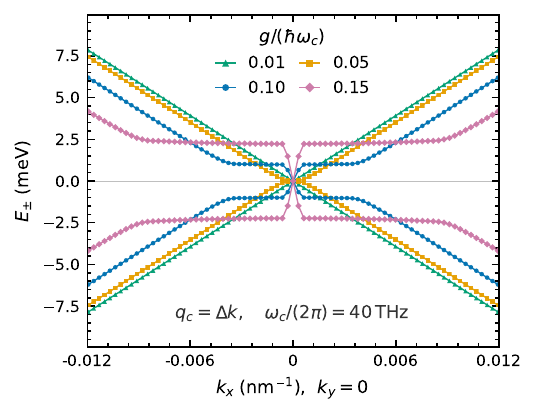}%
  }
  \caption{\label{fig:graphene_bands}
  Graphene dispersion parallel to the polarization direction of the $x$-polarized cavity.
  (a) Dependence on the momentum width \(q_c\) at fixed
  \(g/\hbar\omega_c=0.10\). Increasing \(q_c/\Delta k\) makes the interaction
  shorter ranged and progressively restores the low-energy continuum.
  (b) Dependence on the coupling strength at fixed \(q_c=\Delta k\).
  Increasing \(g/\hbar\omega_c\) enhances both the energy scale and momentum
  extent of the reconstructed region. The exact zero-energy Dirac point
  survives in all cases.}
\end{figure}

Figure~\ref{fig:graphene_bands} shows the zero-temperature energy bands along the cavity-polarization direction, $k_y=0$ (results for $k_x=0$ presented in Ref.~\cite{SM}).
In a realistic setup, the finite sample size $L_s$ discretizes the electronic momentum with spacing $\Delta k=2\pi/L_s$, while the lateral extent $L_c$ of the cavity field produces a momentum cutoff $q_c\approx2\pi/L_c$.
The ratio $q_c/\Delta k\approx L_s/L_c$ therefore measures how well the finite sample resolves the spatial variation of the cavity field.
In Fig.~\ref{fig:qc_band}, we fix $g/\hbar\omega_c=0.10$, take $L_c=20~\mu\mathrm{m}$, and vary $q_c/\Delta k$.
For large $q_c/\Delta k$, the interaction smoothly renormalizes the Dirac dispersion, including its Fermi velocity.
As $q_c/\Delta k$ decreases, the interaction becomes increasingly nonlocal and dominated by forward scattering, driving the finite-$k_x$ states toward nearly flat positive- and negative-energy branches and producing the Dirac-cone collapse.
When $q_c\lesssim\Delta k$, the cavity field becomes uniform on the sample, leaving only a narrow connection between the reconstructed branches and the symmetry-protected Dirac point.
In the strictly forward-scattering limit $q_c\to 0$, the collapsed dispersion can mimic a true gap in momentum-integrated observables ~\cite{liuCavitymediatedElectronelectronInteractions2025}.
Nevertheless, the exact Dirac crossing survives under a symmetry-preserving regularization, as discussed in Ref.~\cite{SM}.

Fig.~\ref{fig:g_band} instead fixes the range $q_c=\Delta k$ and varies the light--matter coupling strength.
At $g/\hbar\omega_c=0.01$, the dispersion remains close to the original Dirac cone.
Increasing $g/\hbar\omega_c$ raises the characteristic energy of the quasi-gap and broadens its momentum region.
At the strongest coupling shown, the spectrum appears gapped over a broad momentum interval, yet the Dirac node remains exactly at $E_{\pm}(\mathbf 0)=0$.
Its survival throughout both parameter sweeps demonstrates that symmetry protects the Dirac point independently of the interaction range and coupling strength, even as the surrounding cone collapses.
This distinguishes the reconstructed state from a genuine symmetry-breaking mass gap.

These results show that an experimentally resolvable Dirac-cone collapse requires both sufficiently strong coupling and a cavity field that remains sufficiently uniform across the sample.
However, the dispersions in Fig.~\ref{fig:graphene_bands} already exhibit a modification in their slopes before this regime is reached.
As quantified in Ref.~\cite{SM}, the Fermi velocity is initially reduced along the cavity polarization and enhanced in the perpendicular direction.
Once the Dirac cone is collapsed, the parallel velocity reverses this trend and exceeds $v_F$.
This anisotropic velocity renormalization therefore provides a potentially accessible signature of cavity-induced reconstruction at weaker coupling and for less uniform cavity fields.

\begin{figure}[t]
  \centering
  \subfloat[\label{fig:DOS}]{%
    \includegraphics[width=0.8\linewidth]{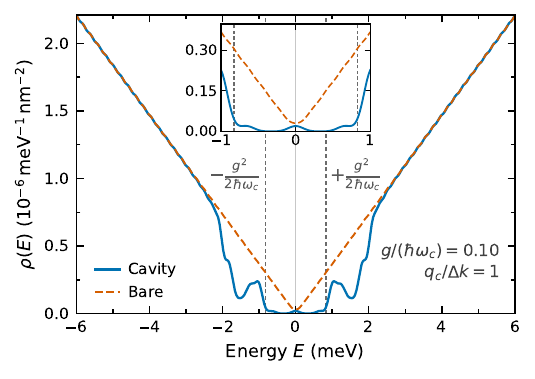}%
  }
  \vspace{-0.5cm}
  \subfloat[\label{fig:optical_conductivity}]{%
    \includegraphics[width=0.8\linewidth]{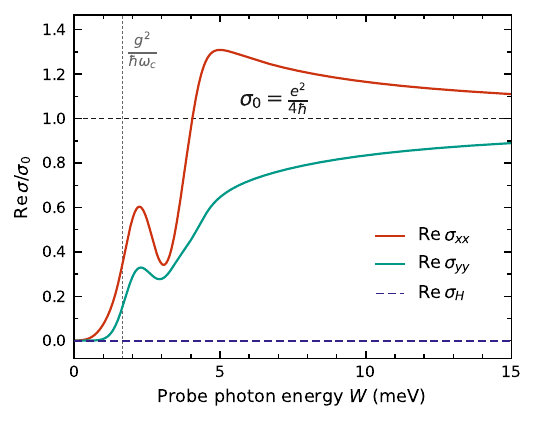}%
  }
    \caption{\label{fig:graphene observables}
    Electronic and optical signatures of Dirac-cone collapse.
    (a) Density of states near the Dirac point for the collapsed Dirac cone (solid) and bare graphene (dashed).
    The inset magnifies the quasi-gapped region and resolves the small but nonzero DOS at finite energies within it.
    The vertical dotted lines mark $E=\pm\Gamma_{\mathrm{total}}/2$.
    (b) Real parts of the longitudinal and Hall optical conductivities, normalized by $\sigma_0=e^2/(4\hbar)$.
    The longitudinal response is strongly suppressed at low probe energies and becomes anisotropic above the absorption threshold, whereas the Hall conductivity remains zero.
    The cavity calculations use $g/\hbar\omega_c=0.10$, $q_c/\Delta k=1$, and $\omega_c/(2\pi)=40~\mathrm{THz}$.}
\end{figure}

\textit{Spectroscopic signatures of Dirac-cone collapse.---} 
Although no true gap opens, the collapsed Dirac cone retains only a narrow low-energy continuum around the protected crossing, which carries little spectral weight.
As shown in Fig.~\ref{fig:DOS}, the DOS is strongly depleted within $|E|\lesssim\Gamma_{\mathrm{total}}/2=g^2/(2\hbar\omega_c)$ and remains suppressed over an energy scale of order $\Gamma_{\mathrm{total}}$.
The inset resolves a small but nonzero DOS at finite energies within this window, confirming a quasi-gap rather than a true spectral gap.
The depletion is gradually filled as $k_{\mathrm B}T$ approaches the interaction scale $\Gamma_{\mathrm{total}}$, and is largely washed out for higher temperature (shown in Ref.~\cite{SM}).
A small peak appears near the edge of this depleted region because of the flat dispersion along $k_x$ of the reconstructed bands.
However, the band is flattened only along one direction rather than forming a two-dimensional flat band, so the DOS remains below that of bare graphene for the parameters shown.

One of the most direct experimental signatures of the quasi-gapped band structure is the optical conductivity.
Within the present Hartree--Fock approximation, the weak probe couples through the bare electronic vertices, while the cavity-modified eigenstates determine the optical transitions.
For \(h_{\mathrm e}(\mathbf k)=\hbar v_F(k_x\sigma_x+k_y\sigma_y)\), the optical vertices are
\begin{equation}
\mathcal V_{\alpha}
=
\frac{\partial h_{\mathrm e}(\mathbf k)}{\partial k_{\alpha}},
\qquad
\mathcal V_x=\hbar v_F\sigma_x,
\qquad
\mathcal V_y=\hbar v_F\sigma_y.
\label{eq:main_optical_vertices}
\end{equation}
Writing the probe-photon energy as $W=\hbar\Omega$, the absorptive interband contribution to the real part of the conductivity is
\begin{align}
\frac{\operatorname{Re}\sigma_{\alpha\beta}(W)}{\sigma_0}
={}&
4\pi g_{\mathrm d}
\int\frac{d^2k}{(2\pi)^2}
\delta_{\eta_\sigma}
\left[
W-2E(\mathbf k)
\right],\nonumber\\
\times&\frac{
\operatorname{Re}\!\left[
\langle u_-(\mathbf k)|\mathcal V_\alpha|u_+(\mathbf k)\rangle
\langle u_+(\mathbf k)|\mathcal V_\beta|u_-(\mathbf k)\rangle
\right]
}{
2E(\mathbf k)
}
\nonumber\\
\times&\left\{
f[-E(\mathbf k)]-f[E(\mathbf k)]
\right\}
\qquad
\alpha,\beta=x,y.
\label{eq:main_optical_conductivity}
\end{align}
Here $\sigma_0=e^2/(4\hbar)$ is the interband conductivity of charge-neutral graphene at zero temperature, and $g_{\mathrm d}=4$ accounts for the spin and valley degeneracy.
The states $\lvert u_\pm(\mathbf k)\rangle$ are the self-consistently determined conduction- and valence-band eigenstates with energies $\pm E(\mathbf k)$, respectively.
The function $f(\varepsilon)$ is the Fermi--Dirac distribution. 
Energy conservation requires $W=2E(\mathbf k)$ for a vertical interband transition. In the numerical calculation, the Dirac delta function $\delta_\eta$ is replaced by a normalized Gaussian (details in Ref.~\cite{SM}).

Figure~\ref{fig:optical_conductivity} shows that both longitudinal conductivities $\sigma_{xx}$ and $\sigma_{yy}$ are strongly suppressed below the characteristic threshold $g^2/(\hbar\omega_c)$.
A small subthreshold response persists because finite $q_c$ leaves the narrow low-energy continuum connected to the Dirac point, while the Gaussian broadening introduces additional spectral weight.
At exactly $W=0$, however, the vertical-transition condition selects only the two degenerate states at $\mathbf k=0$.
This transition transfers neither energy nor momentum, yielding no regular interband absorption.
At energies well above the reconstructed region, both longitudinal components approach the universal bare-graphene value $\sigma_0$, while their difference reflects the optical anisotropy imposed by the cavity polarization.
The absence of regular interband absorption at $W=0$ should not be identified with vanishing DC conductivity, since DC transport also depends on intraband carriers, scattering, disorder, contacts, and the order of limits \cite{tworzydloSubPoissonianShotNoise2006,zieglerMinimalConductivityGraphene2007,stauberConductivitySuspendedNonsuspended2008}.
The collapsed state therefore remains a gapless semimetal with a quasi-gapped optical response, rather than a conventional insulator.

We also calculate the Hall conductivity, defined as the antisymmetric off-diagonal response,
$
\sigma_{\mathrm H}
=
(\sigma_{xy}-\sigma_{yx})/2.
$
The full Kubo response vanishes at all probe frequencies, consistent with the time-reversal symmetry preserved by the linearly polarized cavity.

We finally assess the experimental feasibility of observing Dirac-cone collapse in a graphene--cavity setup.
For an order-of-magnitude estimate, we take the vacuum vector-potential amplitude of a mode with effective volume $V_{\mathrm{eff}}$ to be $A_{\mathrm{vac}}\simeq\sqrt{\hbar/(2\epsilon_0V_{\mathrm{eff}}\omega_c)}$.
Using $g=e v_FA_{\mathrm{vac}}$, a confined mode with $V_{\mathrm{eff}}\sim L_c^3$ gives
$
\frac{g^2}{\hbar\omega_c}
\simeq
0.23~\mathrm{meV}
\left[\frac{1~\mathrm{THz}}{\omega_c/(2\pi)}\right]^2
\left(\frac{1~\mu\mathrm{m}}{L_c}\right)^3 .
$
From coupling-strength considerations alone, the relevant energy scale may therefore be accessible in established terahertz platforms, including subwavelength split-ring resonators~\cite{scalariUltrastrongCouplingCyclotron2012b,maissenUltrastrongCouplingField2014} and photonic crystal cavities~\cite{zhangCollectiveNonperturbativeCoupling2016,tayMultimodeUltrastrongCoupling2025}.


However, once the finite interaction range is taken into account, the nonlocality imposes more stringent constraints, making the effect considerably more challenging to realize in conventional setups.
First, the collapse requires $q_c\lesssim\Delta k$, or equivalently $L_s\lesssim L_c$, so that the sample lies within the approximately uniform region of the cavity field.
To suppress an appreciable number of electronic states, however, the collapsed region must extend over a finite momentum range, characterized by $g^2/(\hbar^2\omega_cv_F)$.
A necessary condition is therefore $g^2/(\hbar^2\omega_cv_F)\gtrsim\Delta k=2\pi/L_s$, which, using the estimate above, becomes
$
0.055
\left[\frac{1~\mathrm{THz}}{\omega_c/(2\pi)}\right]^2
\frac{(1~\mu\mathrm{m})^3}{V}
\frac{L_s}{1~\mu\mathrm{m}}
\gtrsim 1.
$
Reducing $L_s$ helps satisfy $L_s\lesssim L_c$ but increases $\Delta k$, thereby requiring a stronger light-matter interaction to resolve the collapse, which imposes a more stringent constraint.

These constraints suggest a general design principle: the cavity field should be strongly confined perpendicular to graphene while remaining extended and approximately uniform in plane.
Because the mode volume $V$ depends on confinement in all three dimensions, whereas $q_c$ is governed by the lateral profile, such anisotropic confinement can enhance the coupling without shortening the in-plane interaction range.
Split-ring resonators supplemented by a metallic cover to strengthen out-of-plane confinement could implement this geometry ~\cite{jeanninUltrastrongLightMatter2019,wangEvidenceVacuumenhancedSuperconductivity2026}.
Surface plasmon and phonon polaritons offer another possibility through their deep-subwavelength out-of-plane confinement~\cite{tormaStrongCouplingSurface2015,caldwellLowlossInfraredTerahertz2014}, although their in-plane momentum is preferred to be small.
Anisotropic materials such as $\alpha$-MoO$_3$ could additionally favor a particular polarization direction ~\cite{maInplaneAnisotropicUltralowloss2018}.
Even when the conditions for a fully developed collapse are not met, partial reconstruction may remain observable through the anisotropic renormalization of the Fermi velocity \cite{rioloTuningFermiLiquids2025}.
The velocity components could be resolved directly by angle-resolved photoemission spectroscopy, while Landau-level or cyclotron-resonance spectroscopy would probe changes in the combined velocity scale $\sqrt{v_x^{\mathrm{eff}}v_y^{\mathrm{eff}}}$.
Together, these observables provide complementary signatures of vacuum-dressed graphene beyond the regime of a fully developed Dirac-cone collapse.

\textit{Discussion.---} 
In summary, we have shown that the spatial range of cavity-mediated interactions can qualitatively reshape the electronic structure at a fixed interaction strength.
In graphene coupled to a linearly polarized cavity, increasing this range drives a nonlocality-induced collapse of the Dirac cone.
While symmetry protects the Dirac crossing itself, it does not prevent the surrounding low-energy continuum from being displaced to finite energies. 
The resulting quasi-gap manifests as a depleted density of states and a pronounced optical absorption threshold.
Together, these features identify the collapsed cone as a distinct gapless electronic regime rather than a conventional symmetry-breaking insulator.

More broadly, our results suggest that the spatial structure of cavity fields deserves the same attention as frequency, polarization, and coupling strength in cavity QED.
Since the effects of photon-mediated interactions depend on their range relative to the system size, both cavity and sample dimensions enter explicitly into the many-body problem.
For graphene, this leads to competing requirements of field confinement to enhance the coupling and field uniformity across the sample to achieve Dirac-cone collapse.
Beyond graphene, our results motivate exploring the interplay between cavity-mediated nonlocality, symmetry, and correlations in a broader class of quantum materials.

\begin{acknowledgments}
We thank Simone Latini, Xinle Cheng, and Jingkai Quan for fruitful discussions.
This work was supported by the Cluster of Excellence "CUI: Advanced Imaging of Matter" of the Deutsche Forschungsgemeinschaft (DFG) -- EXC 2056 -- project ID 390715994, the European Research Council (ERC-2024-SyG UnMySt-101167294), and the Max Planck-New York City Center for Non-Equilibrium Quantum Phenomena.
D.M.K. acknowledges funding from the Deutsche Forschungsgemeinschaft (DFG, German Research Foundation) - 531215165 (Research Unit ``OPTIMAL'').
V.R. acknowledges the financial support provided by the Villanova University Summer Grant program during the summer of 2026. 
This research was also supported in part by grant NSF PHY-2309135 to the Kavli Institute for Theoretical Physics (KITP). 
\end{acknowledgments}

\bibliographystyle{apsrev4-2}
\bibliography{reference}

\end{document}